\documentclass[10pt]{article}
\usepackage[a4paper,margin=2.2cm]{geometry}
\usepackage{mathptmx}
\usepackage[scaled=0.92]{helvet}
\usepackage[T1]{fontenc}
\usepackage[utf8]{inputenc}
\usepackage{microtype,graphicx,booktabs,tabularx,makecell,xcolor,setspace,authblk}
\usepackage[labelfont=bf,labelsep=period,font=small,justification=raggedright,singlelinecheck=false]{caption}
\usepackage[super,sort&compress,comma]{natbib}
\usepackage[colorlinks=true,linkcolor=black,citecolor=black,urlcolor=blue!50!black]{hyperref}
\usepackage{lineno}
\usepackage{rotating}
\newcommand{\nLitStudC}{0.87}
\newcommand{\nForStudC}{0.80}
\newcommand{\nLitLFC}{0.70}
\newcommand{\nForClip}{0.69}
\newcommand{\nCandMin}{294}
\newcommand{\nCandMax}{2{,}152}
\newcommand{\nNCand}{11{,}667}
\newcommand{\nLitN}{1{,}924}
\newcommand{\nProPtyS}{0.91}
\newcommand{\nProPtyLF}{0.67}
\newcommand{\nYdPFour}{0.85}  
\newcommand{\nYdPAll}{0.86}  
\newcommand{\nYdStudLo}{0.84}  
\newcommand{\nYdStudHi}{0.86}  
\newcommand{\nWrOilLead}{+0.07 (+0.02 to +0.13)}  
\newcommand{\nWrOilRegions}{5 of 6}  
\newcommand{\nWrOilPos}{77}  
\newcommand{\nWrOilAltLo}{$-$0.02}  
\newcommand{\nWrOilAltHi}{+0.08}  
\newcommand{\nSdOilHOne}{12}  
\newcommand{\nWrResLead}{$-$0.04 ($-$0.08 to +0.01)}  
\newcommand{\nWrResRegions}{6 of 6}  
\newcommand{\nWrResPos}{89}  
\newcommand{\nSdResHOne}{0}  
\newcommand{\nWrMinLead}{+0.14 (+0.06 to +0.22)}  
\newcommand{\nWrMinRegions}{6 of 7}  
\newcommand{\nWrMinPos}{108}  
\newcommand{\nSdMinHOne}{20}  
\newcommand{\nWrPtyLead}{+0.18 (+0.11 to +0.24)}  
\newcommand{\nWrPtyRegions}{6 of 6}  
\newcommand{\nWrPtyPos}{433}  
\newcommand{\nSdPtyHOne}{20}  
\newcommand{\nWrLfLead}{+0.10 (+0.05 to +0.15)}  
\newcommand{\nWrLfRegions}{4 of 4}  
\newcommand{\nWrLfPos}{337}  
\newcommand{\nSdLfHOne}{20}  
\newcommand{\nWrForLead}{+0.08 (+0.03 to +0.13)}  
\newcommand{\nWrForRegions}{7 of 7}  
\newcommand{\nWrForPos}{196}  
\newcommand{\nSdForHOne}{20}  
\newcommand{\nWrLitLead}{+0.11 (+0.05 to +0.15)}  
\newcommand{\nWrLitRegions}{7 of 7}  
\newcommand{\nWrLitPos}{627}  
\newcommand{\nSdLitHOne}{20}  
\newcommand{\trTypeN}{133}
\newcommand{\trType}{132}
\newcommand{\trTypeControl}{127}
\newcommand{\trOilN}{191}
\newcommand{\trOil}{55}
\newcommand{\trOilControl}{48}
\newcommand{\trOilTotal}{77}
\newcommand{\trTypeTotal}{433}
\newcommand{\trTypeAll}{654}
\newcommand{\trOilAll}{943}
\newcommand{\jtPalm}{0.07}
\newcommand{\jtType}{0.12}
\newcommand{\jtReservoir}{0.08}
\newcommand{\jtDraws}{2{,}000}
\newcommand{\edMine}{0.05}

\newcommand{\blSevTiles}{60}
\newcommand{\blSevFilCand}{33}
\newcommand{\blSixFil}{925}
\newcommand{\blSixFilCand}{521}
\newcommand{\blSixApSt}{0.0455}
\newcommand{\blSixApFdi}{0.0038}
\newcommand{\blSixApSig}{0.0129}
\newcommand{\blSixDetSt}{30{,}111}
\newcommand{\blSixMin}{120}
\newcommand{\blSevMin}{60}
\newcommand{\blSevLabels}{3{,}000}
\newcommand{\blQcFoundSt}{44}
\newcommand{\ncBenchPass}{220}  
\newcommand{\rfSeedsN}{20}  
\newcommand{\gSPrec}{5.9}  
\newcommand{\gSPopAll}{30{,}111}  
\newcommand{\gJPrec}{25}  
\newcommand{\revHone}{3}
\newcommand{\revDominant}{95.4}
\newcommand{\revEqual}{+0.032}
\newcommand{\revPair}{+0.074}
\newcommand{\revBelow}{10}
\newcommand{\revAbove}{3}
\newcommand{\revInside}{4}
\newcommand{\revGaps}{28}
\newcommand{\revPriceBase}{5.00}
\newcommand{\revPriceWrite}{6.25}
\newcommand{\revPriceRead}{0.50}
\newcommand{\revPriceOut}{25.00}

\newcommand{\chkTargets}{4}
\newcommand{\mergeRuns}{10}

\title{\textbf{Distilling vision--language models into satellite classifiers without expert labels as training targets}}
\author[1]{Bertrand Rouet-Leduc}
\author[2]{Claudia Hulbert}
\affil[1]{Kyoto University}
\affil[2]{Geolabe}
\date{}

\usepackage{placeins,float}

\begin{document}
\maketitle

\begin{abstract}

\noindent\textbf{Satellite imagery provides a nearly continuous record of human activities and environmental change across the Earth. However, extracting information from this record using deep learning generally requires experts to annotate large numbers of images for each new application. Here we show that vision--language models can interpret written descriptions of environmental targets and supply the training labels of satellite image classifiers. We distil the interpretations of four vision--language models into lightweight classifiers and evaluate them against independent expert observations. Across seven selected applications, the classifiers achieve a mean area under the receiver operating characteristic curve of 0.84--0.86, compared with 0.86 when trained directly on expert labels. In a separate test specified before labelling, our approach outperforms four alternative methods on three of four targets. Our results suggest that knowledge expressed in natural language can reduce the need for expert annotation when developing new applications of satellite imagery.}
\end{abstract}

\section*{Introduction}
The Sentinel-2 satellites image the land surface and coastal waters every few days, at resolutions down to 10~m. From this record we can follow the disappearance of a forest almost anywhere on Earth. However, to assess the consequences of forest loss we often need to know whether the trees were harvested for replanting or cleared permanently for agriculture\citep{curtis2018}. The distinction may be apparent to an interpreter from the shape of the clearing, its surroundings and the sequence of images before and after the trees disappeared. Teaching a classifier to make the same distinction usually requires the interpreter to repeat this assessment for many clearings. At sea, identifying floating litter poses a similar problem. Both litter and seaweed can stand out against the surrounding water in the near infrared\citep{biermann2020,hu2021,topouzelis2021review,qi2020floating}. Here again, the shape and surroundings of a patch of floating material can help identify it. We refer to targets distinguished from their look-alikes in this way as context-defined.

To make these distinctions at scale, we often rely on expert interpretation of examples. Global maps of the
drivers of forest loss\citep{curtis2018,sims2025}, the inventories of litter windrows\citep{cozar2024} and of Arctic thaw
slumps\citep{arts2025}, and the databases of mines\citep{maus2020mining,maus2022} and oil-palm plantations\citep{descals2021} all
draw on visual interpretation of thousands of images, points or polygons. A new question can require much of this work to be repeated.

Foundation models trained on satellite imagery can help us learn a new distinction from fewer examples\citep{jakubik2023prithvi,cong2022satmae,prithvi2,brown2025}. The gains vary considerably among applications\citep{pangaea}, and fitting a supervised classifier to the new target still requires labels.

One way of specifying what to look for in an image is to describe it in words. Contrastive image--text models\citep{radford2021clip,remoteclip,siglip2} compare an image with a short description and can score a large archive without training on the target. However, the score can depend on the wording of the description. General-purpose vision--language models (VLMs) can read a longer definition, consider several look-alikes and explain their answers. Counting and locating objects in satellite images remain difficult for some of these models\citep{zhang2024gpt4v,geobenchvlm}. Models developed specifically for remote sensing can answer questions about changes between dates and locate features described in words\citep{teochat,geochat2024,li2024vlmrs}. Applying a general-purpose VLM to every image in an archive can nevertheless be costly (Methods).

Knowledge distillation\citep{hinton2015distilling} offers a way to limit the number of images the VLM needs to examine. A classifier can learn from several imperfect sources of labels\citep{ratner2016dataprogramming,ratner2020snorkel}, including the predictions of another model. A student can benefit from unlabelled images scored by a teacher\citep{xie2020} and can sometimes outperform its supervisor\citep{burns2023,fujimura2025}. How well it learns depends in part on the errors in the training labels\citep{song2023noisy}. In text classification, investigators have trained classifiers on the answers of large language models\citep{pangakis2024} and found that such models can outperform crowd workers on several annotation tasks\citep{gilardi2023chatgpt}. How much of the information that experts convey by labelling individual satellite images can they convey by describing what to look for?

Here we developed a procedure in which we describe an environmental target and the features that distinguish it from its look-alikes. We use a frontier large language model (LLM) with vision capabilities as the teacher. This model reads the description and labels a sample of Sentinel-2 images. We train a much smaller classifier, the student, on these answers. Once trained, the student can classify new images without further calls to the teacher.

We compare the same classifier trained on the answers of four different teachers and on expert labels. We find that the source of the training labels makes little difference to the mean performance across seven selected applications, although it can make a considerable difference to individual applications. We stress that experts still define the target, often guide the selection of images and provide the observations used to evaluate the students. We examine the importance of this selection by considering both the classification of sites in existing inventories and the search for rare accumulations of floating matter in entire satellite scenes.

\section*{Results}
\subsection*{From a written description to training labels}
\begin{figure}[H]
\centering
\includegraphics[width=\textwidth]{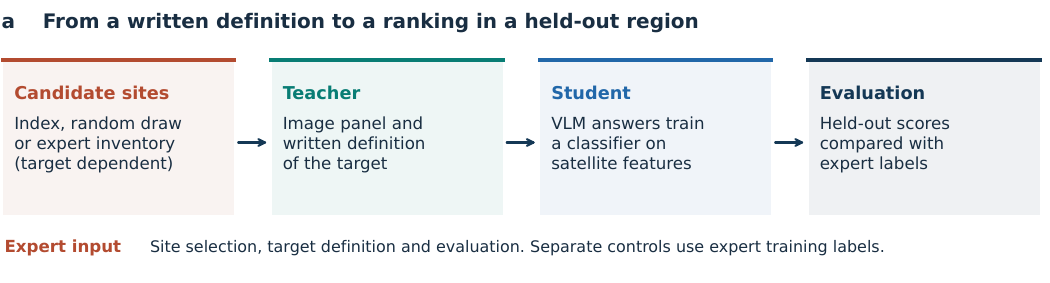}\\[2pt]
\includegraphics[width=\textwidth,trim=0 0 0 180pt,clip]{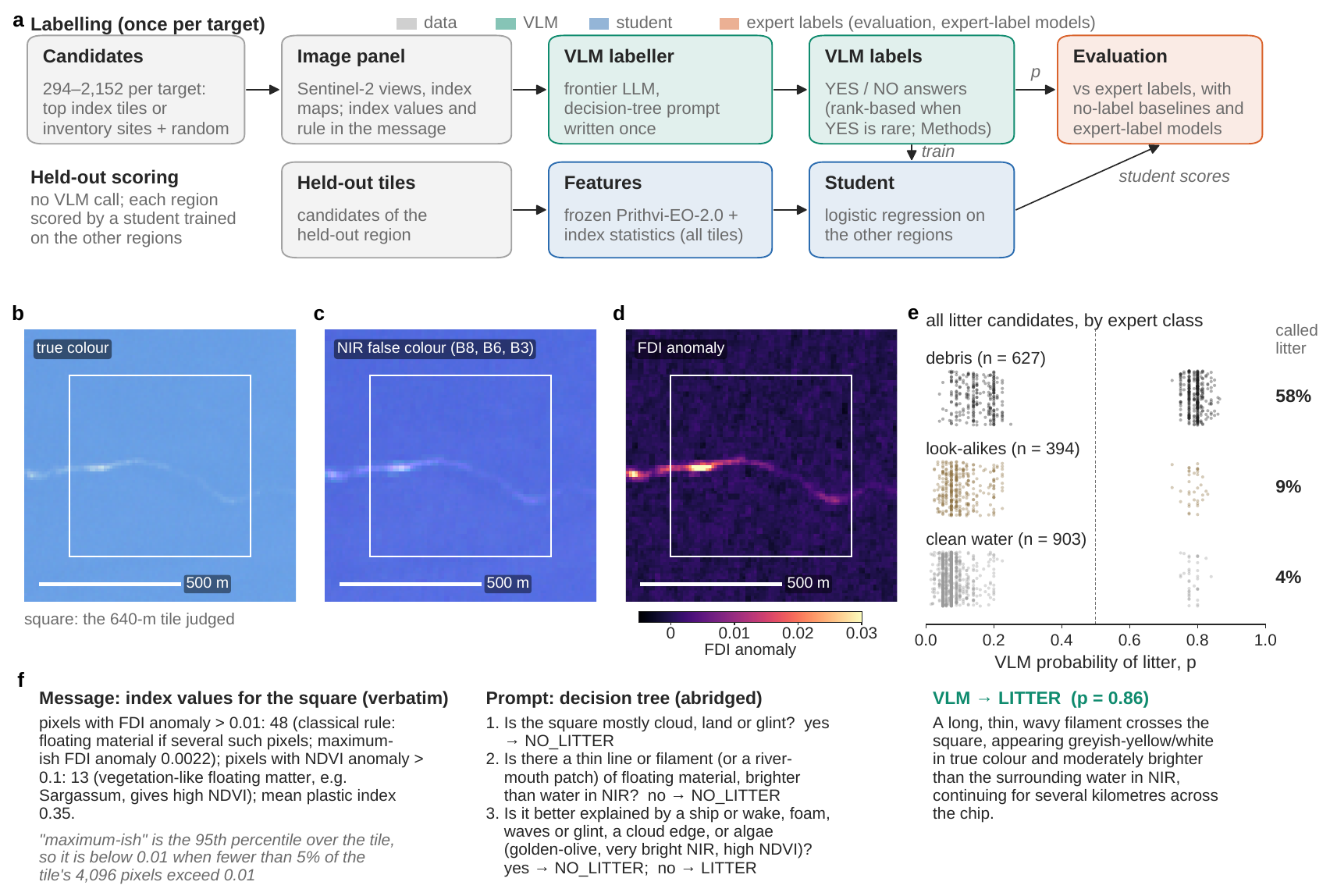}
\caption{\textbf{Method, and what the VLM teacher sees.} \textbf{a}, A VLM labels \nCandMin{}--\nCandMax{} candidate tiles per
target from an image panel, with the index values in the message and a decision-tree prompt. A student, a logistic
regression on frozen Prithvi-EO-2.0 features and index statistics, is trained on its yes or no answers in all regions but one and
scores the candidates of the held-out region without calling the VLM.
Expert inventories can determine which sites enter the sample. We evaluate the teacher and student against expert labels and train separate supervised controls.
\textbf{b--d}, One floating-litter candidate, a Mediterranean
windrow\citep{cozar2024}: true colour (\textbf{b}); near-infrared (B8), red-edge (B6) and green (B3) false colour at a fixed scale,
in which floating material is bright (\textbf{c}); and the floating-debris-index (FDI) anomaly on water pixels (\textbf{d}). White
square, the 640-m tile judged, part of the 2.56-km chip shown to the VLM. \textbf{e}, the teacher's litter score for all
\nLitN{} litter candidates by expert class (dots spread vertically only; dashed line, decision threshold), with the share called
litter; $p=0.5\pm c/2$ for a yes or no answer with stated confidence $c$. \textbf{f}, For the candidate of b--d: the index values sent
with the panel, verbatim (the label ``maximum-ish'' in that message denotes the tile's 95th percentile), the prompt's decision tree
(abridged) and the teacher's answer. The score is a confidence transformation without probability calibration. The teacher distinguishes a fraction of the debris from other bright floating material, although it misses some of the debris identified by interpreters.}
\label{fig:method}
\end{figure}

Figure~\ref{fig:method}a summarises the procedure. For each target we draw candidate tiles, squares of 320~m to 1.28~km cut from
Sentinel-2 scenes, either at the highest values of a spectral index and at random or at the sites of an existing inventory with its
look-alikes. We show the primary teacher (LLM~1 in the figures) an image panel of each candidate (the tile in true colour and in a false colour chosen for the
target, a zoom, the surrounding scene, a before image where the target is a change, and maps of the relevant spectral indices,
Fig.~\ref{fig:method}b--d) and a prompt of about a page, which describes the target and each known look-alike and ends in a decision
tree (Fig.~\ref{fig:method}f). It answers yes or no with a confidence and a sentence of reasoning. For the four pre-specified targets, each prompt was fixed before calls and was
not tuned against expert labels. The student is a logistic regression on frozen features of the Prithvi-EO-2.0 foundation
model\citep{prithvi2}, concatenated with index statistics of the tile. It is trained on the teacher's answers in all regions but one
and scores the held-out region, each region in turn. The student learns from the binary answers alone. The explanations and confidence scores do not enter this fit.

Figure~\ref{fig:method}e illustrates the distinction between detecting floating material and identifying it as litter. \textit{Sargassum} is a brown seaweed which, like litter, can accumulate in long narrow filaments at the sea surface. A filament of seaweed can therefore give a strong response in the floating debris index\citep{biermann2020}. In the litter benchmark, which draws on the classes of MARIDA\citep{kikaki2022}, we count a tile labelled as seaweed among the negatives, since the material sought here is debris. In one such example the teacher rejects a filament on account of its golden colour, although the index places it among the top 3\% of candidates. In the Mediterranean application below, where we seek accumulations of floating matter irrespective of composition, such a filament can itself be a target.

\subsection*{What does the teacher add to a spectral index or an image--text model?}
\begin{figure}[H]
\centering
\includegraphics[width=\textwidth]{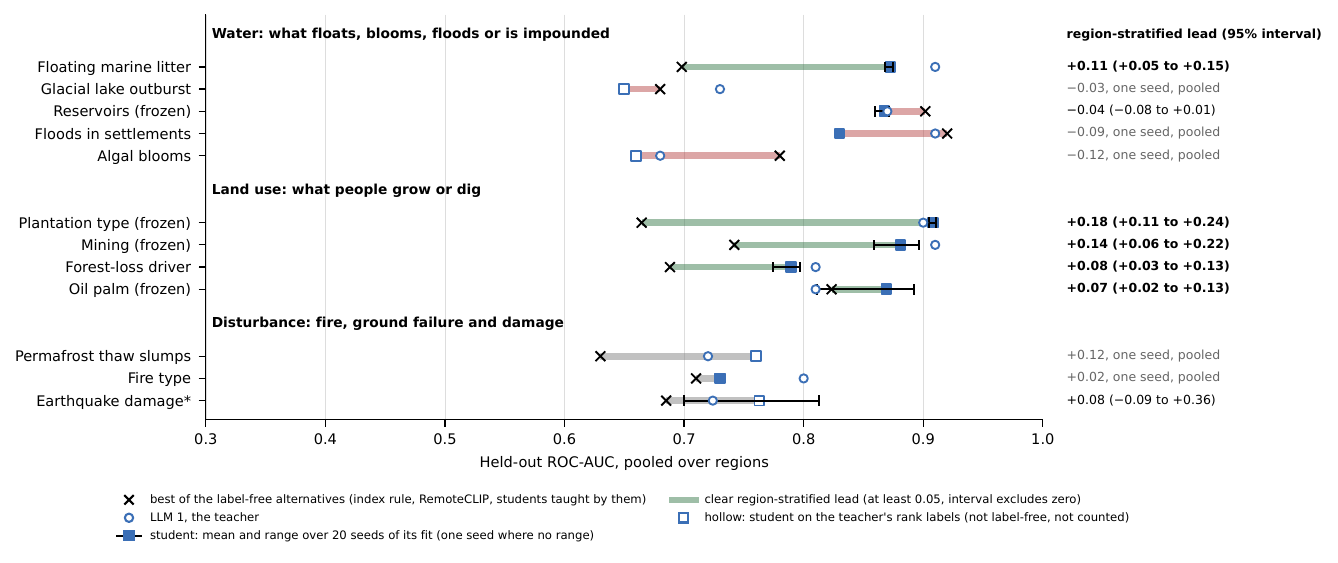}
\caption{\textbf{Performance on held-out regions.} For each target the cross marks the best of the index, RemoteCLIP and their respective students, the circle the teacher and the square our student. We selected the strongest alternative and the direction of the index on the evaluation data, favouring the comparator. For the six refitted targets the square and whisker give the mean and range over \rfSeedsN{} fits. Hollow squares indicate training on ranks with the positive fraction supplied. Green bars indicate a clear within-region gain (right, 95\% intervals, Table~\ref{tab:counts}). Grey estimates use a single pooled fit. For earthquake damage we refitted within Türkiye using spatial blocks after finding almost no intact training tiles in the other events (asterisk). We specified the four targets marked frozen in advance. The largest consistent gains include targets as different as floating litter and plantation type, whereas the result for oil palm varies appreciably between fits.}
\label{fig:where}
\end{figure}

We first ask whether a spectral index or the similarity of an image to a short description could supply equally useful training labels. For each we evaluate both the original ranking and the ranking obtained by training the same student on that source of labels (Fig.~\ref{fig:where}). We use RemoteCLIP\citep{remoteclip} to measure image--text similarity. We measure the probability that a positive example is ranked above a negative one, giving half credit for ties (area under the receiver operating characteristic curve, hereafter ROC-AUC). We find the clearest improvement on two of the eight benchmark targets. For floating litter, the ROC-AUC increases from \nLitLFC{} for the index to \nLitStudC{} for the student, and for distinguishing permanent conversion of forest from temporary loss, from \nForClip{} for RemoteCLIP to \nForStudC{} for the student. Training the classifier on the index or on RemoteCLIP does not reproduce these gains.

We note that these comparisons are retrospective. For both targets, existing reference data helped us select the examples, and the prompts gave the teacher an estimate of the proportion of positives. In the Mediterranean, when we compare the litter candidates with other tiles from the very same scenes, the student and the index perform similarly. On other targets, such as algal blooms, a simple alternative already outperforms the teacher. On yet others the teacher identifies so few positives that we have to specify how many candidates to retain from its ranking. We exclude these cases from our count of successful applications.

\subsection*{Testing the procedure on four targets specified in advance}
To test how often the procedure improves on an existing ranking, we specified four new comparisons, the alternatives and the improvement in ROC-AUC required for success, and withheld the reference labels used for scoring until we had recorded the predictions (Methods). We required a gain of at least 0.05 in ROC-AUC over the strongest of the four alternatives, supported by a test accounting for the four comparisons. The student met the criterion on \revHone{} of \chkTargets{} targets in the original test. We obtained a particularly large gain in distinguishing industrial from smallholder oil-palm plantations, for which the ROC-AUC increased from \nProPtyLF{} to \nProPtyS{}. We also found an improvement for mining and for identifying oil palm, whereas the best alternative performed better at distinguishing reservoirs from natural lakes.

Table~\ref{tab:counts} shows how often we recover these results when we repeat the fit using the same teacher responses and different partitions of the training data. Mining and plantation type meet the criterion in every fit. In both cases an expert inventory tells us where to look, either in the vicinity of known mines or within mapped oil palm. Finding oil palm among randomly sampled land points is a different problem. When we withhold Southeast Asia, only five positive answers remain for training. In this case the result depends both on the partition used for fitting and on how much weight we give each region. For oil palm, Southeast Asia supplies \revDominant\% of the positive--negative pairs within regions. Giving each region equal weight reduces the gain for oil palm from \revPair{} to \revEqual{} at the original fit. Oil palm and plantation type also share some evaluation sites, so these tests provide dependent evidence. For reservoirs a further difficulty is that the written definition includes lakes raised by a weir, whereas the reference is an inventory of dams.

Beating these four alternatives leaves open the question of how well the same classifier would perform if an expert supplied its training labels. Before labelling, we specified two further tests. We asked how closely the student would approach a classifier trained on expert labels and whether we could anticipate success from the teacher's answers alone. Only for mining and oil palm could we rule out a loss of more than 0.03 in ROC-AUC relative to expert training under the specified test (Methods). After opening the scoring file we found that a duplication in matching candidates had introduced unjudged tiles into the expert controls. We report the corrected comparison. The rankings of the student and its four original alternatives were unaffected. Finally, a rule intended to anticipate success from the teacher's answers met its numerical criteria but predicted success for every new target. It did not identify the failure on reservoirs.

\begin{table}[H]
\centering\small
\caption{\textbf{Sensitivity to regularisation folds and geographic weighting.}
The counts use \rfSeedsN{} fits and 2{,}000 bootstrap draws per fit. Each requires a pooled gain of at least 0.05 over the best of the index, RemoteCLIP or their two students.
The four prospective targets also require a one-sided Holm-adjusted $p<0.025$.
The remaining targets use an unadjusted two-sided 95\% interval above zero.
The within-region column gives the mean gain in correctly ranked positive--negative pairs from the same region, with a 95\% interval resampling units within regions conditional on the fitted models.
Both analyses are post hoc. Among the four targets specified in advance, the two for which expert inventories guide sampling meet the criterion in every fit.}
\label{tab:counts}
\resizebox{\textwidth}{!}{%
\begin{tabular}{lllcccl}\toprule
Target & Family & Candidates & Fits meeting rule & Regions scored & Positives & Within-region gain\\\midrule
Plantation type & specified in advance & expert-labelled oil-palm points & \nSdPtyHOne{} & \nWrPtyRegions{} & \nWrPtyPos{} & \nWrPtyLead{}\\
Mining & specified in advance & around inventoried mines & \nSdMinHOne{} & \nWrMinRegions{} & \nWrMinPos{} & \nWrMinLead{}\\
Oil palm & specified in advance & random points & \nSdOilHOne{} & \nWrOilRegions{} & \nWrOilPos{} & \nWrOilLead{}\\
Reservoirs & specified in advance & random lakes & \nSdResHOne{} & \nWrResRegions{} & \nWrResPos{} & \nWrResLead{}\\
Floating litter & benchmark & inventory, by class & \nSdLitHOne{} & \nWrLitRegions{} & \nWrLitPos{} & \nWrLitLead{}\\
Forest-loss driver & benchmark & interpreters' sample, by class & \nSdForHOne{} & \nWrForRegions{} & \nWrForPos{} & \nWrForLead{}\\
Landfills, United States & check against a register & sites of a register & \nSdLfHOne{} & \nWrLfRegions{} & \nWrLfPos{} & \nWrLfLead{}\\
\bottomrule\end{tabular}}
\end{table}

\subsection*{How closely do students approach classifiers trained on expert labels?}
To estimate how much the choice of teacher affects this comparison, we gave four frontier LLMs with vision capabilities (Methods) the same images and instructions. We chose the seven applications after seeing the results of the first teacher. They include the two benchmark successes, the same four targets tested above and the open or closed status of landfills in a US register\citep{lmop}.

\begin{figure}[H]
\centering
\includegraphics[width=\textwidth]{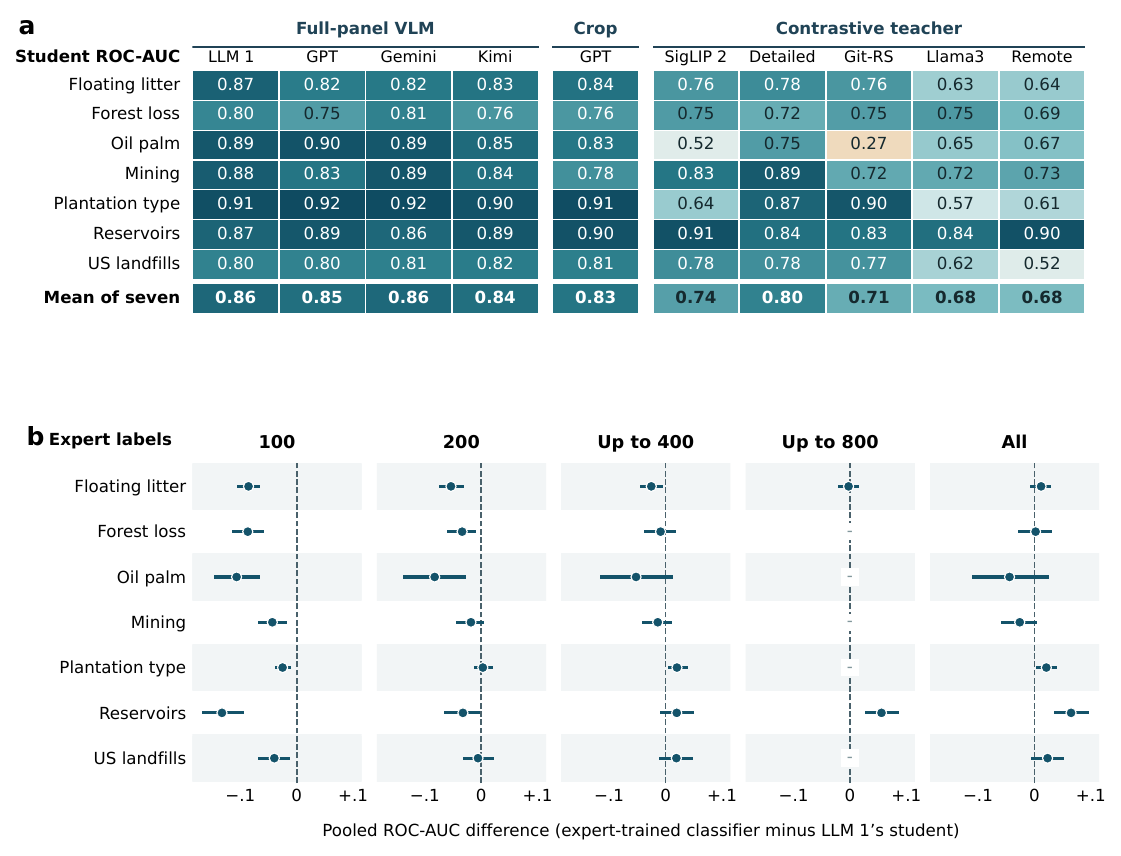}\\[3pt]
\includegraphics[width=.95\textwidth]{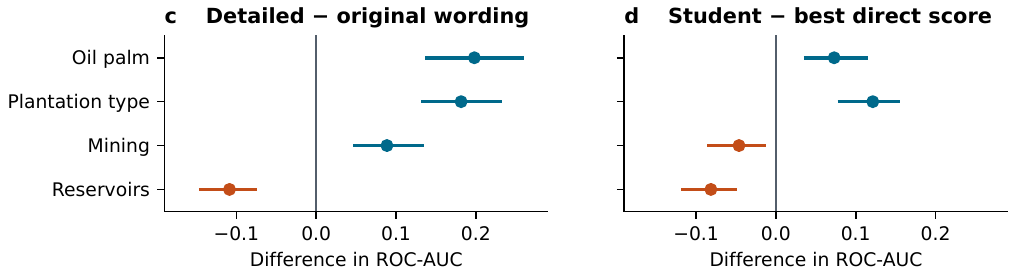}
\caption{\textbf{How teacher choice and expert training budgets affect ranking.}
\textbf{a}, Pooled held-out ROC-AUC at seed zero for seven targets chosen after observing outcomes.
Darker blue indicates higher scores. The first four students learned from binary answers to identical panels and prompts.
Crop denotes GPT-6.1~Sol given only the true-colour crop and short sentence pair.
The remaining students learned from contrastive scores, labelling the top fraction specified by the primary teacher's positive rate in the training regions of each fold.
SigLIP~2 used the first wording or a detailed alternative. Git-RS, Llama3 and Remote denote Git-RSCLIP, Llama3-MS-CLIP and RemoteCLIP.
\textbf{b}, Pooled ROC-AUC of the same architecture trained on expert labels minus that of the student trained on the answers of the primary teacher.
Points to the right of zero favour expert training.
Each point averages 20 fits per arm. Expert subsamples were stratified by class and capped at the available training size. A dash denotes an unavailable budget.
Bars show paired 95\% percentile intervals over 1{,}000 resamples of the evaluation units.
Each resample recomputes both scores before subtraction, conditional on the realised training draws, prompts and held-out predictions.
Intervals omit the variation from new teacher calls, new training samples and task selection.
\textbf{c}, Effect of changing the wording alone on SigLIP~2. \textbf{d}, Difference between the original student and the highest ROC-AUC among four direct SigLIP~2 rankings and their standardised mean. We repeat the choice in each of \jtDraws{} paired bootstrap samples of evaluation units (95\% intervals). Both comparisons are retrospective.}
\label{fig:teachers}
\end{figure}

Although the four teachers often disagree on individual images, the mean ROC-AUC of their students ranges from \nYdStudLo{} to \nYdStudHi{} across the seven applications (Fig.~\ref{fig:teachers}a). Training the same classifier on up to 400 expert labels per training set gives a mean ROC-AUC of \nYdPFour{}, and using all available expert labels gives \nYdPAll{} (Fig.~\ref{fig:teachers}b).

The effect of changing the source of the labels varies considerably between applications. Of the \revGaps{} paired intervals comparing the students with the classifier trained on all available expert labels, \revBelow{} favour expert training, \revAbove{} favour the student and only \revInside{} lie wholly within an illustrative margin of $\pm0.03$. On further targets we also find substantial differences between teachers, particularly when one of them identifies very few positives.

How much of this information can we convey simply by changing the wording supplied to an image--text model? We keep the images shown to SigLIP~2\citep{siglip2} fixed and describe the target and its look-alikes in greater detail. This change improves the ranking of oil palm, plantation type and mining, but makes it harder to distinguish reservoirs from lakes (Fig.~\ref{fig:teachers}c). We then allow ourselves to choose the best direct ranking for each task using the evaluation labels, an advantage unavailable when mapping a new target. Our student still leads by \jtType{} in ROC-AUC for plantation type and \jtPalm{} for oil palm. SigLIP~2 leads by \edMine{} for mining and \jtReservoir{} for reservoirs (Fig.~\ref{fig:teachers}d). The choice of comparison thus changes which tasks appear to benefit from distillation. These exploratory tests isolate the effect of wording within SigLIP~2. The student and SigLIP~2 also differ in the images and information they receive.

\subsection*{Which images would an interpreter examine first?}
In practice an interpreter may have time to examine only a fraction of the images. We therefore ask how often the target occurs among the highest scoring fifth of sites in each region. Of the \trTypeN{} oil-palm sites selected by the student, the inventory identifies \trType{} as industrial plantations, compared with \trTypeControl{} for the best direct SigLIP~2 ranking. Industrial plantations are common in this sample (\trTypeTotal{} of \trTypeAll{} sites). Finding oil palm among randomly sampled land points is harder. Of \trOilTotal{} oil-palm sites among \trOilAll{} points, the student recovers \trOil{} in the first \trOilN{} inspections, compared with \trOilControl{} for SigLIP~2. The order reverses for mining and reservoirs. We obtain the same ordering when we give each region equal weight in computing ROC-AUC. These comparisons measure numbers of images examined. The time needed to interpret an image can vary between sites.

\subsection*{Sensitivity to the training sample}
\begin{figure}[H]
\centering
\includegraphics[width=\textwidth]{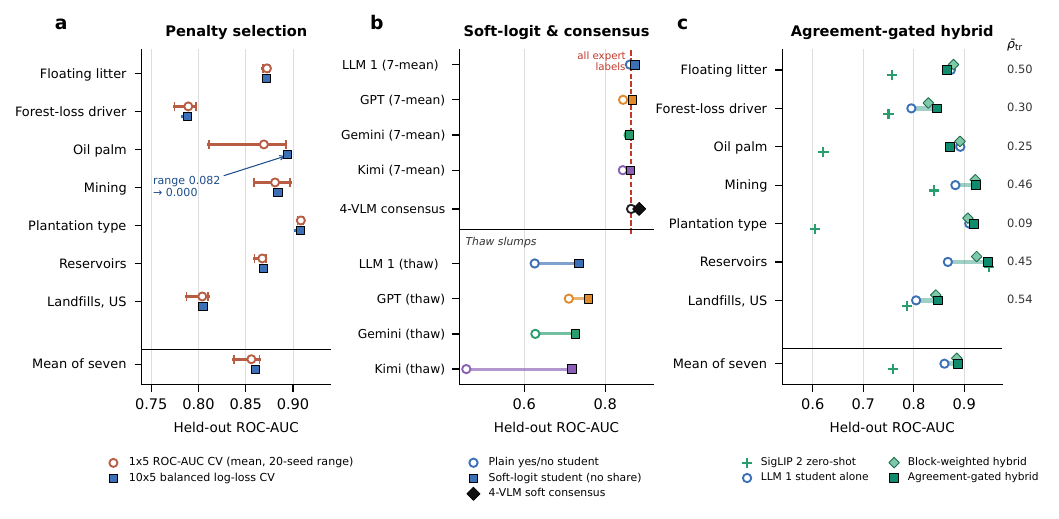}
\caption{\textbf{Exploratory comparisons on previously evaluated targets.}
\textbf{a}, Means and ranges across \rfSeedsN{} single splits and sets of ten splits (\rfSeedsN{} sets for oil palm and \mergeRuns{} otherwise). The bottom row averages means and endpoints separately.
\textbf{b}, Students trained with binary answers or teacher confidence. The binary consensus requires at least two yes answers out of four. The dashed line marks the seven-target expert mean.
\textbf{c}, Combining teacher and contrastive scores using their training-region agreement ($\bar{\rho}_{\rm tr}$, mean across folds). The comparisons reuse the same evaluation data. For oil palm, repeating the choice of regularisation across partitions reduces sensitivity to how the few positive examples are divided.}
\label{fig:upgrades}
\end{figure}

For oil palm, each partition used to select the regularisation of the classifier can leave as few as one positive example for validation. Repeating the partition and selecting the regularisation on the average prediction loss greatly reduces the spread between fits (Fig.~\ref{fig:upgrades}a). This procedure cannot supply the missing examples from outside Southeast Asia. We also examine whether several teachers can label an image jointly, and whether agreement with a contrastive model on the training regions can guide the combination of their scores (Fig.~\ref{fig:upgrades}b,c). We devised these comparisons after examining the results, and their generalisation remains to be tested.

\subsection*{Searching entire satellite scenes for floating matter}
All the preceding comparisons start with a collection of candidate images. To assess the ability of our approach to find a rare phenomenon at sea, we apply it to a succession of entire Sentinel-2 scenes. Converging currents concentrate floating material into long narrow filaments, called windrows. We use a published spectral index\citep{cozar2024} to locate possible windrows and train a student on the answers of a teacher shown examples from 2019. We then compare the scores of the student with a Mediterranean inventory compiled by six interpreters, withholding the matches with that inventory until scoring (Methods).

\begin{figure}[H]
\centering
\includegraphics[width=\textwidth]{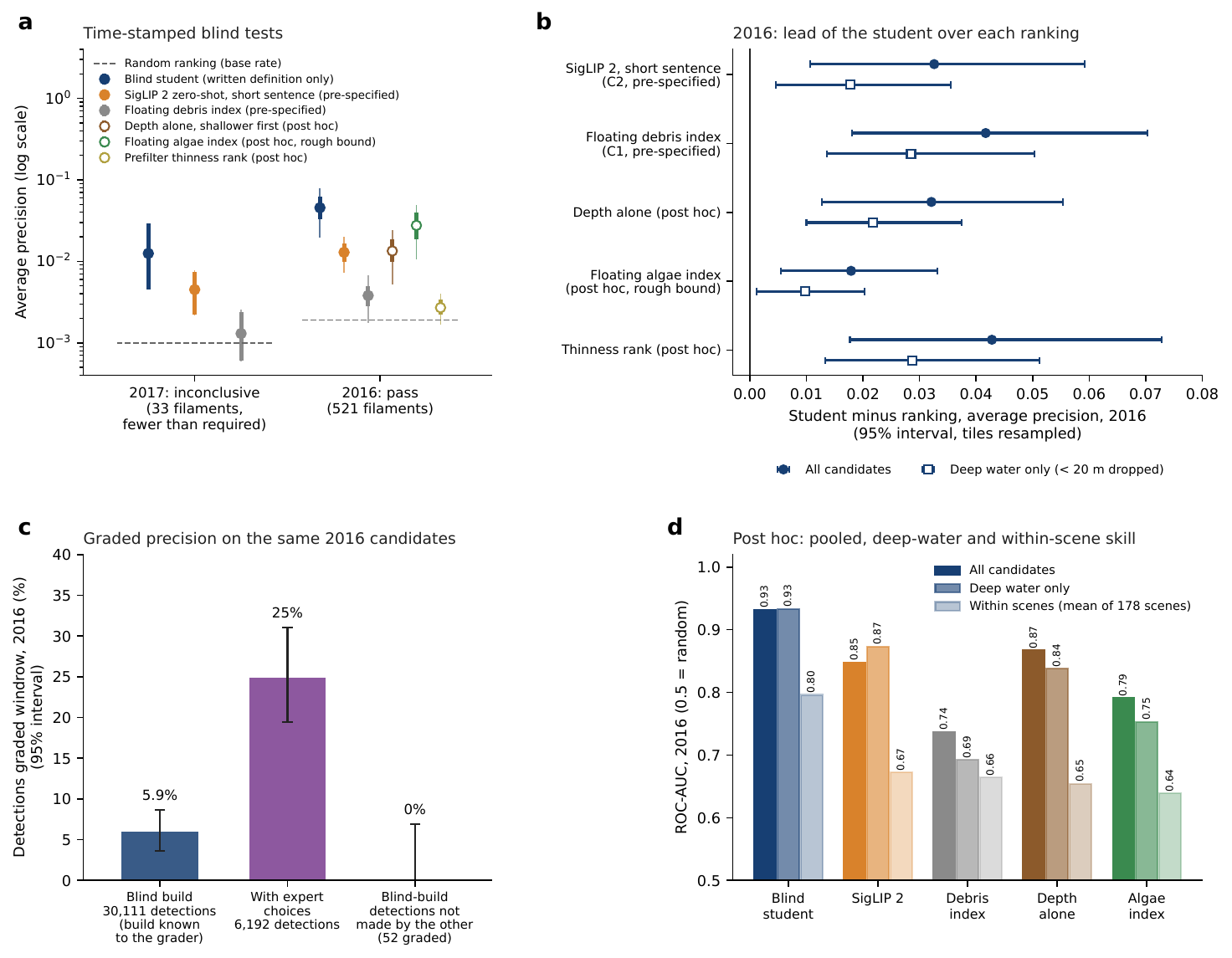}
\caption{\textbf{Blind tests on Mediterranean windrows.} \textbf{a}, Average precision (AP) for the student, SigLIP~2 and the floating debris index. The dashed line gives the frequency of catalogue matches. Thick and thin whiskers give 95\% intervals from resampling scenes and tiles, respectively. In 2017 only \blSevFilCand{} filaments reached the candidates, fewer than the \blSevMin{} required. We increased the number of candidates retained per scene and the number of tiles for the subsequent 2016 test. Hollow symbols in \textbf{a} show additional rankings examined afterwards. \textbf{b}, Paired differences in AP for 2016 across all candidates and, retrospectively, over water at least 20~m deep (95\% tile intervals). \textbf{c}, Weighted precision estimated by one author from images shown without score, stratum or catalogue match. The first grading concerned the blind classifier alone. The second mixed detections from both classifiers without identifying the classifier. \textbf{d}, Retrospective comparison of pooled, deep-water and within-scene ROC-AUC. In the second test, the student ranks catalogued windrows above both specified alternatives, although only a small fraction of its detections are judged to be windrows.}
\label{fig:blind}
\end{figure}

Our first blind test, on 2017 imagery, is inconclusive. Too few catalogued filaments reach the classifier to meet the minimum we had set in advance (Fig.~\ref{fig:blind}a). Informed by that result, we specify a second test on 2016 imagery, allowing more candidates per scene and covering more tiles with the same trained classifier. Of \blSixFil{} catalogued filaments, \blSixFilCand{} reach the candidate set. In this second test the student ranks catalogued windrows above the competing methods, with an average precision of \blSixApSt{} against \blSixApSig{} for SigLIP~2 and \blSixApFdi{} for the floating debris index. Its detections also coincide with the catalogue more often than expected by chance within the same scenes. The second test thus meets all three criteria, after a change in the search informed by the first test.

How often would we actually find a windrow among the detections? One of us examined a sample of images without knowing the scores or catalogue matches. At the threshold set on the training year, \gSPopAll{} detections cover \blQcFoundSt\% of the catalogued filaments. Only \gSPrec\% of detections were judged to be windrows after weighting the sample, with clouds, haze and glint accounting for many of the false detections. In a subsequent comparison on the same candidates, the corresponding estimate reached \gJPrec\% for a detector developed with knowledge of the catalogue (Fig.~\ref{fig:blind}c). The training years, sampling, wording, threshold and grading conditions differed. The comparison illustrates how much the precision of the search can vary even when the same model supplies the training labels. The visual test concerns floating matter of any composition and supplies no independent confirmation that a filament contains litter.

\FloatBarrier
\section*{Discussion}
Compiling inventories of mines on land or of windrows at sea requires extensive visual interpretation of satellite imagery\citep{maus2020mining,cozar2024}. In our experiments, the instructions we gave a vision--language model generally fit on a single page for each application. From the answers of the model, a classifier learned, for example, to distinguish industrial plantations from smallholdings and to identify floating litter among other materials at the sea surface. We assessed both distinctions in regions withheld from training.

Although the four vision--language models often disagree on the interpretation of individual images, the classifiers trained on their answers reach mean ROC-AUCs of \nYdStudLo{} to \nYdStudHi{} across seven selected applications, compared with \nYdPAll{} using all available expert training labels. We note that these applications include the two for which we obtained the clearest improvements in the initial benchmark. Moreover, of the \revGaps{} comparisons on individual targets, \revBelow{} favour expert training and \revAbove{} favour the student. The similarity of the averages gives us little indication of how many expert annotations we could dispense with for a new application.

The choice of images to show the teacher appears particularly important. Of the four targets specified in advance, the two for which we improved on the four original alternatives in all \rfSeedsN{} fits were also the two for which an inventory guided our search (Table~\ref{tab:counts}). We knew where to look for mines and where oil palm was grown. At sea, the initial selection of images excluded so many windrows that we could not assess the classifier under the conditions we had set. When we broadened the search for the second test, the classifier ranked catalogued windrows above the competing methods, yet only \gSPrec\% of its detections were judged to be windrows.

Distilling the answers of a frontier LLM into a classifier allows us to limit the number of images the LLM has to interpret. At the prices of our experiments, a single pass over the \nNCand{} benchmark candidates would cost about US\$\ncBenchPass{} at the upper rate for our litter example (Methods). Once we have trained the classifier, we can apply it to subsequent acquisitions without further calls to the LLM. The time an interpreter would save also depends on the number of false detections. In the case of windrows, we could measure this saving by recording how long it takes to find a given number of confirmed windrows in a second sea, with and without the classifier.

In many applications of deep learning to satellite imagery, we first ask experts to interpret a sample of images and use their answers to train a classifier. Our results suggest that we can sometimes reverse this order and use the classifier to decide which images to ask experts to interpret. Where an expert map already exists, it may provide a better ranking, as we found for the global map of forest-loss drivers\citep{sims2025,wriarchive} in the Brazilian Legal Amazon. For a new application, however, even an imperfect ranking could help us measure the extent of a rare phenomenon. We could, for instance, draw a stratified random sample of equal-area sites, sampling more densely where the classifier suggests that the phenomenon occurs. By including sites missed by the initial search and weighting each stratum by its area, we could estimate the total area affected and the uncertainty on this estimate\citep{olofsson2014accuracy}. Independent observations can also be used to correct the bias in estimates based on model predictions\citep{angelopoulos2023ppi}.

Consider, for example, the fraction of tree cover loss that is permanent. We can already follow the loss of tree cover across the Earth at yearly intervals\citep{hansen2013}, and the combined Landsat and Sentinel-2 record now allows us to monitor vegetation loss at revisit intervals of one to four days\citep{pickens2025}. Yet a constant rate of tree cover loss could conceal a steady increase in deforestation. The area permanently converted to agriculture could increase as the area harvested for timber and replanted decreases. By interpreting images of 600 sample blocks distributed around the world, Tyukavina et al.\citep{tyukavina2026} estimated that 29\% of global tree cover loss in 2018 resulted in long-term conversion to other land uses.

Our classifier distinguished permanent conversion from temporary loss with a ROC-AUC of \nForStudC{} in the retrospective benchmark. We stress that the reference for each site was the dominant driver of loss over several years\citep{sims2025,wriarchive}. To determine how the fraction of permanent conversion varies from year to year, we could use the classifier to guide the sampling of each year's clearings and examine the land use of each site over the following three years. Comparing this approach with simple random sampling would allow us to establish whether we can resolve smaller changes in the rate of permanent conversion for the same number of expert observations.

We have shown that some of the distinctions an expert makes in interpreting satellite images can be expressed in words and transferred to a classifier through a vision--language model. We hope that the ability to train a classifier from such a description will help us follow the expansion of agriculture, mining and settlements across the Earth as systematically as we now follow the loss of tree cover.

\section*{Methods}
\subsection*{Sentinel-2 data and targets}
We use individual Sentinel-2 Level-1C acquisitions for the windrow search. Other targets use single dates, image pairs or composites, including
images screened with Cloud Score+ in Google Earth Engine and imagery supplied with benchmark datasets. The benchmark has eight context-defined targets
(floating marine litter\citep{cozar2024,kikaki2022}, the driver of forest loss\citep{sims2025,hansen2013}, thaw
slumps\citep{arts2025}, fire type inferred from persistence, glacial-lake outbursts\citep{lutzow2023}, floods in settlements\citep{bonafilia2020,worldcover}, cyanobacterial
blooms\citep{caml} and earthquake damage), five index-defined controls and one target on which we developed the prompt format. The four targets specified in advance are reservoirs (HydroLAKES reservoir and controlled-lake flags\citep{hydrolakes}, based mainly on GRanD\citep{lehner2011grand}), oil palm and plantation type (validation points of Descals et al.\citep{descals2021}) and
mining (overlap with mapped mining land use\citep{maus2020mining}). The official references are the landfill register of the US Environmental
Protection Agency\citep{lmop}, landfill permits in England\citep{england}, dam registers of Brazil and the United States\citep{snisb,nid}, Brazilian deforestation maps and degradation alerts\citep{prodes,diniz2015deterb} and a national land-cover map\citep{mapbiomas,collectionten}. Tiles with
intermediate reference values are not scored.

\subsection*{Candidate tiles and image panels}
A candidate is a tile of 320~m to 1.28~km inside a larger image chip. On the benchmark, candidates are the tile with the highest
index score per image plus random tiles, or the sites of an inventory with its look-alikes (for litter, catalogued windrows,
debris polygons and look-alike polygons, each with one random other tile of its chip, and for forest loss the interpreters'
sample cells, up to 75 per region and class). For the targets specified in advance, candidates are lakes of 2 to 50~km$^2$ drawn
at random, points of a simple random sample, the points among them that experts labelled oil palm, and bare-ground points picked
by an index around mines drawn at random. A panel shows
the tile in true colour and in a target-specific false colour with sharp pixels, a zoom, the whole chip, a before image where
relevant and a row of index maps, and the message gives the index statistics of the tile.

\subsection*{Labelling with vision--language models}
Each prompt describes the panel, the target and every known look-alike, gives a decision tree and fixes the answer format (class,
type, confidence, one sentence of reasoning).
We checked formatting on a few benchmark panels without scoring the answers. On the four prospective targets, no candidate panels were used to check the prompts before the freeze.
The primary teacher was Opus~5 (Anthropic, LLM~1 in the figures). The other three teachers were GPT-6.1~Sol (OpenAI, high reasoning effort), Gemini~3.1~Pro (Google) and Kimi~K3 (Moonshot AI). We queried all four models in October 2026 using the same prompts, panels and encoding.
For confidence $c$, the score was $0.5+c/2$ for yes and $0.5-c/2$ for no, without probability calibration.
Cohen's $\kappa$ measures agreement between teachers over all candidates.

\subsection*{Training and evaluation across regions}
A student is a class-balanced, L2-regularised logistic regression on frozen features of Prithvi-EO-2.0\citep{prithvi2} (the patch
tokens that fall in the tile, averaged, for one date or for two dates and their difference), concatenated with index statistics of
the tile. All features are standardised on the training set, and the regularisation strength is chosen among seven values by
random, label-stratified inner cross-validation with up to five folds on the teacher's answers. The training labels are the teacher's yes or no answers. Every region is scored by a student trained on the other regions only, because spatial autocorrelation can inflate performance under random cross-validation\citep{ploton2020spatial} (six or seven continents or sub-continents, seven sea regions for litter,
four census regions for landfills).

For the comparison with expert training (Fig.~\ref{fig:teachers}b), we kept the classifier architecture and the division into training and evaluation regions fixed. We drew class-stratified subsamples of the expert-labelled training data up to the number available in each fold. We also fitted the classifier using all available training labels. For each comparison we averaged over 20 fits per arm and resampled the same evaluation units for both arms. The resulting intervals describe uncertainty conditional on the fitted predictions.
\subsection*{Exploratory student fits}
For Fig.~\ref{fig:upgrades} we refitted the baseline with scikit-learn and selected the logistic penalty using class-balanced log loss averaged over ten stratified five-fold splits of the training regions. We repeated this procedure on \rfSeedsN{} disjoint sets of split seeds for oil palm and \mergeRuns{} for each other target. The original selection rule used one split per fit and \rfSeedsN{} seeds per target. The samples can recur across splits.

For each valid answer of confidence $c$ we took the logit of $0.5\pm c/2$ clipped to $[0.01,0.99]$, with the positive sign for yes. We standardised logits within training regions separately by teacher and used one teacher or the average of all four on complete cases. We fitted ridge regression to standardised targets, choosing among eleven logarithmically spaced penalties from $1$ to $10^5$ by five-fold Spearman correlation. We standardised predictions against the training predictions and applied the logistic function. Missing scores received 0.5.

For the hybrid we used the primary teacher's standardised logit $z$ and the standardised original SigLIP~2 score $s$ in the training regions. The ridge target was the standardised value of $(1-\lambda)z+\lambda s$, where $\lambda=0.8\min(0.5,\max(0,\rho))$ and $\rho$ is their training Spearman correlation. We used standardised Prithvi features, indices and SigLIP~2 scores, multiplied respectively by $1$, $0.3\sqrt{d_P/d_I}$ and $0.35(0.15+\lambda)\sqrt{d_P}$, where $d_P$ and $d_I$ count Prithvi features and indices. The block-weighted logistic comparator used $0.25\sqrt{d_P}$ for the last multiplier. These weights were exploratory.

\subsection*{Alternative sources of training labels}
The alternatives are the standard index rule of each target, in the direction that gives the higher ROC-AUC on the test data
(which favours it), zero-shot RemoteCLIP (cosine similarity of the true-colour crop with a description of the target minus that
with a description of its negation), and the same student trained on the top-scored tiles of either. Image resizing and normalisation can make simple transfer baselines competitive in remote sensing\citep{corley2024revisiting}, and contrastive teachers (SigLIP~2, Git-RSCLIP, Llama3-MS-CLIP) were added after the benchmark results were known. Their students are trained on the
top-scored tiles at the primary teacher's share of yes answers estimated in the training regions. For SigLIP~2 we wrote four pairs of texts per target before computing any
score and used the model directly with each pair and with their mean, and as a teacher with three of them, which gives eight
variants.

\subsection*{Evaluation metrics}
We report the ROC-AUC on held-out regions against expert labels, pooled over regions, and the lead of the student trained by the primary teacher over the
best label-free alternative. A lead is clear when it is at least 0.05 and its 95\% interval excludes zero (the value of 0.05 was
set after most benchmark results had been seen, and the rule does not test that the lead exceeds 0.05); for the four targets
specified in advance the rule fixed beforehand is used (below). Pooled scores concatenate the scores of separately fitted fold
models, which are not on one scale, and on oil palm this makes the pooled lead depend on the seed of the fit. After seeing this we
added, as a robustness analysis, a region-stratified ROC-AUC: the number of pairs of one positive and one negative tile of the same
held-out region that a classifier ranks correctly (ties counted as half), divided by the number of such pairs, over all regions with
at least one tile of each class. It is computed for each of 20 seeds of the cross-validation folds and averaged, for the student and
for the alternative alike (a single-score alternative has no seed), with a 95\% interval from 500 resamples of scenes or spatial
blocks within regions. Fifteen other definitions of the within-region estimate (minimum numbers of tiles per class, weights by
candidates, positives or regions) give oil-palm leads from \nWrOilAltLo{} to \nWrOilAltHi{}. Pooled
results, operating points and comparisons between teachers are given at the first seed unless stated. Intervals do not refit the
student and therefore do not include the variability of the teacher.

\subsection*{Test specified in advance}
To separate the generation of hypotheses from their test\citep{nosek2018prereg}, before any VLM call on the four new targets we fixed the candidate rules and seeds, the imagery, the prompts (written
from the documentation of the datasets, with no share of positives stated), the primary teacher (one pass), the student,
the alternatives, the resampling units and the criteria. The criterion for a target was a pooled lead of at least 0.05 with a
one-sided bootstrap $p<0.025$ after a Holm correction over the four targets, and the criterion for the test was that at least two
targets meet it (H1).
We used 10{,}000 bootstrap resamples of evaluation units, holding the sample's strongest comparator fixed.
For H2 the lower one-sided 95\% bound on student minus best expert-trained ROC-AUC had to reach $-0.03$.
For H3 we predicted H1 from the student's apparent gain when judged against the primary teacher's labels, calling success at 0.05.
The criteria were at least three correct calls and Spearman $\rho\geq0.7$ across 14 retrospective and four prospective examples.
The expert scoring file was opened after the students were trained and predictions committed.

For the four new targets, the original decisions use the stored fit. Subsequent partitions vary the choice of regularisation on the same observations and do not provide independent replications.

\subsection*{Windrow tests}
A companion manuscript examines the Mediterranean windrow detector in detail. Both manuscripts use the same windrow tests and grading samples. Here we use these observations to assess transfer from classification of selected tiles to a search over entire scenes.
We read all Sentinel-2 Level-1C products of a tile and year with at most 60\% cloud cover. For the blind build, \blSevTiles{} test tiles and 30
disjoint training tiles were drawn with fixed seeds among the tiles of the public Sentinel-2 index in the Mediterranean with at least
20\% of sea. The prefilter applies the spectral index of Cózar et al.\citep{cozar2024} (their Supplementary Section~2.1.7) on water pixels, removes land (Natural Earth),
clouds (the Level-1C mask) and turbid or glinted water (the default clear-water tests of ACOLITE), and keeps the $K$ thinnest
connected components of each scene as candidate 640-m cells. The primary teacher labelled \blSevLabels{} candidate cells of 2019 scenes of
the training tiles with a prompt drafted in one pass and used unedited. It was written, without tools, by a separate frontier LLM (Opus~5.5, Anthropic), from a brief
written by the AI coding assistant that prepared the test: one literature definition sentence written by the authors
(citing refs.\citep{cozar2024,biermann2020}), a description of the panel and the four-line answer format (the assistant's context could hold the titles, but no text, of the authors' project notes, none
of which is a windrow prompt). The student is the benchmark's
student trained on these labels only, with no rule, and its threshold gives 1.0 detection per scene on 20\% of the training scenes,
held out and never labelled. The floating debris index (share of the cell's pixels with an FDI anomaly above 0.01) and zero-shot
SigLIP~2 with the original short pair of texts were scored on the same candidates. A cell is reference-positive if it lies within one
cell of a catalogued filament of a scanned scene.
For the comparisons with the index (C1) and SigLIP~2 (C2) we required the lower ends of the paired scene-bootstrap 95\% intervals for the AP gains to exceed zero.
For C3 we randomised detections within each scene (10{,}000 draws, one-sided $p<0.01$).
We specified these criteria and recorded the scores before evaluating catalogue matches.
Catalogue access before scoring was limited to the
unchanged removal of tile-days used in earlier work and, in 2016, one count of the catalogued filaments that had a candidate, which
used candidate positions and no score; the only 2016 information used in its design was the catalogue's total for that year, which
entered the expected count behind its minimum of \blSixMin{} filaments. Intervals resample scenes (pre-specified) and tiles (reported
beside them, 1{,}000 draws). The cross-scoring of the blind build with the pipeline developed with the catalogue was run after both test years had been opened.
We define as equal-count coverage the share of catalogued filaments touched by each arm's best \blSixDetSt{} candidates of 2016.
The post hoc reference rankings of 2016 (\texttt{xcheck\_baselines.py}) score every candidate by its EMODnet depth\citep{emodnet} (shallower
first), by the floating algae index or by the prefilter's thinness rank. The deep-water analysis drops the candidates shallower than
20~m from every arm. The within-scene analysis converts each arm's scores to percentiles within their scene and averages the ROC-AUC
over the scenes that hold a reference-positive cell. Chance coverage places, in each scene, as many detections as the arm makes there
at random candidates (1{,}000 draws).

\subsection*{Cost of labelling satellite images}
For the primary teacher we multiplied token usage by archived prices per million tokens.
Base input, cache writes, cache reads and output cost US\$\revPriceBase{}, US\$\revPriceWrite{}, US\$\revPriceRead{} and US\$\revPriceOut{}, respectively.
Charging uncached inputs at the base or write rate gives the litter price range.
For the illustrative cost of a single pass over the benchmark, we multiplied the upper cost per litter candidate by the number of benchmark candidates. This estimate excludes the time required to define the target, prepare the panels and check the results.

\end{document}